\documentclass[11pt,a4paper]{article}
\usepackage{authblk}

\usepackage{amsmath,amssymb,amsfonts,bm,amsthm}

\DeclareFontFamily{U}{mathx}{}
\DeclareFontShape{U}{mathx}{m}{n}{ <-> mathx10 }{}
\DeclareSymbolFont{mathx}{U}{mathx}{m}{n}
\DeclareFontSubstitution{U}{mathx}{m}{n}

\usepackage{xpatch}
\xpatchcmd{\proof}{\itshape}{\bfseries}{}{}

\DeclareMathAccent{\widecheck}{0}{mathx}{"71}
\usepackage{cite}
\usepackage{mathrsfs}
\usepackage{mathalfa}
\usepackage{graphicx}
\usepackage{color}
\usepackage{lscape}
\usepackage{extarrows}
\usepackage{enumitem}
\usepackage{empheq}
\usepackage{listings}
\usepackage{graphicx}
\usepackage[dvipsnames]{xcolor}
\usepackage{chngcntr}
\usepackage{hyperref}
\usepackage{appendix}
\usepackage{tikz}
\usepackage{comment}
\usepackage{braket}
\usepackage{bbm}
\usepackage{pifont}
\usepackage{physics}
\usepackage[english]{babel}
\usepackage[skins,breakable]{tcolorbox}

\usepackage{shuffle}
\usepackage{tocloft}
\usepackage[inline,marginal,final]{showlabels}

\hypersetup{
	colorlinks=true, % 设置链接为彩色
	linkcolor=violet,  % 方程链接
	urlcolor=blue,    % 外部超链接
	anchorcolor=green, % 设置锚点链接的颜色为绿色
	citecolor=violet   % 参考文献链接
}

\newcommand{\as}{\alpha}

\theoremstyle{plain}
\newtheorem{theorem}{Theorem}

\newtheorem{lemma}{Lemma}

\theoremstyle{definition}

\newtheorem{assumption}{Assumption}

\theoremstyle{remark}
\newtheorem{remark}{Remark}

\newcommand{\RN}[1]{%
	\textup{\uppercase\expandafter{\romannumeral#1}}%
}

\title{Covariance Matrices in Long-Range Harmonic Lattices: An Inverse-Closedness Approach}
\author{Xin-Hai Tong\thanks{\href{mailto:xinhai@iis.u-tokyo.ac.jp}{xinhai@iis.u-tokyo.ac.jp}}}
\affil{Department of Physics, The University of Tokyo, 5-1-5 Kashiwanoha, Kashiwa-shi, Chiba 277-8574, Japan}

\begin{document} 
\maketitle

\begin{abstract}
We present a concise proof of the power-law decay of covariance matrices for harmonic lattice systems with long-range couplings at any positive temperature. The proof rests on the inverse-closedness of matrices with off-diagonal power-law decay: the inverse of an invertible matrix whose off-diagonal entries decay algebraically inherits the same decay rate.
\end{abstract}

\section{Introduction}
We consider a quantum harmonic lattice system consisting of a finite collection of quantum harmonic oscillators $(x_{i},p_{i})$ arranged on the sites $i$ of a lattice $\Lambda$, governed by the Hamiltonian
\begin{equation}\label{free_boson}
	\begin{aligned}[b]
		H=\frac{1}{2}\sum_{i\in \Lambda}p_{i}^{2}+\frac{1}{2}\sum_{i,j\in \Lambda}V_{ij}x_{i}x_{j},
	\end{aligned}
\end{equation}
where the couplings are encoded in a potential matrix $\bm{V}$ (defined precisely in Section~2). Despite its simplicity, this model serves as a paradigmatic model across quantum information \cite{Plenio2005,Nachtergaele2007,Anders2007}, statistical mechanics \cite{Cramer2006,Cramer2006a}, and mathematical physics \cite{Schuch2006}. Extensive efforts have investigated its ground-state and finite-temperature properties, including information propagation \cite{Nachtergaele2007}, entanglement \cite{Cramer2006}, and the decay of correlation functions \cite{Cramer2006a}.

The thermal state $\rho_{\beta}\coloneq e^{-\beta H}/\operatorname{Tr}(e^{-\beta H})$ of the quadratic Hamiltonian \eqref{free_boson} is a Gaussian state, so all correlation functions are uniquely determined by its covariance matrix. Earlier work \cite{Cramer2006a} focused on finite-range (e.g., nearest-neighbor) interactions, for which the potential matrix $\bm{V}$ is banded, namely $V_{ij}=0$ whenever the lattice distance $\operatorname{dist}(i,j)$ exceeds a fixed range. Expressing the covariance matrix as a matrix function of $\bm{V}$ (see \eqref{explicit_covariance} below), those analyses established exponential decay of the covariance matrix with spatial separation. By contrast, when the interaction is long-ranged (i.e., $|V_{ij}|$ decays algebraically in $\operatorname{dist}(i,j)$), extending those banded-matrix techniques directly is nontrivial.
In this work, we provide a short proof of the power-law clustering of covariance matrices at all positive temperatures, from which we further deduce a thermal area law \cite{Wolf2008}: the bipartite mutual information is bounded above proportionally to the boundary area.

The key observation is a classical result of Jaffard \cite{Jaffard1990} in harmonic analysis: if the off-diagonal entries of an invertible matrix decay sufficiently fast as a power law (defining the Jaffard class of matrices), then its inverse belongs to the same class. Applying this inverse-closedness property to $z\bm{I}-\bm{V}$ for $z\notin \sigma(\bm{V})$ yields off-diagonal power-law decay of the resolvent $(z\bm{I}-\bm{V})^{-1}$. Holomorphic functional calculus then expresses the covariance matrices as contour integrals weighted by this resolvent, transferring the power-law decay to the covariance matrices. The spectral gap assumption on $\bm{V}$ guarantees the existence of a compact contour enclosing $\sigma(\bm{V})$ while avoiding the singularities on the non-positive real axis.

As will be detailed in the proof, we employ a quantitative (norm-controlled) version of Jaffard's theorem \cite{Shin2019,Groechenig2013} to obtain a control of covariance matrices uniform in system size. Our results also complement recent developments on bosonic clustering in short-range \cite{Tong2026} and long-range \cite{Tong2025} Bose--Hubbard models. While our approach is restricted to quadratic Hamiltonians, it avoids heavy machinery such as interaction-picture cluster expansions and remains valid at arbitrarily low positive temperatures rather than only in the high-temperature regime.

\section{Setup and Main Results}
We now state the mathematical setup and main results precisely, deferring the proofs to the next Section.

Let $D\in \mathbb{N}_{>0}$ and let $\Lambda\subset\subset \mathbb{Z}^{D}$ be a finite $D$-dimensional square lattice, whose cardinality $|\Lambda|$ denotes the system size. With each site $i\in \Lambda$ we associate an infinite-dimensional Hilbert space $\mathcal{H}_{i}\coloneq \ell^{2}(\mathbb{N}_{0})$, so that the total Hilbert space is $\mathcal{H}\coloneq \bigotimes_{i\in \Lambda}\mathcal{H}_{i}$. The canonical position and momentum operators at site $i$ are defined by $x_{i}\coloneq (a_{i}+a_{i}^{\ast})/\sqrt{2}$ and $p_{i}\coloneq (a_{i}-a_{i}^{\ast})/(i\sqrt{2})$, where $a_{i}^{\ast}$ and $a_{i}$ are the bosonic creation and annihilation operators on $\mathcal{H}_{i}$. Let $\bm{V}\in \mathbb{R}^{\Lambda\times \Lambda}$ be a real symmetric matrix, called the potential matrix, and then the harmonic lattice Hamiltonian is given by \eqref{free_boson}.
We denote by $\operatorname{dist}\colon \mathbb{Z}^{D} \times \mathbb{Z}^{D} \rightarrow \mathbb{N}_{0}$ the standard $\ell^{1}$ (taxicab) metric on $\mathbb{Z}^{D}$.
Throughout this work, we impose the following assumptions on $\bm{V}$:
\begin{assumption}\label{assumption_V}
The potential matrix $\bm{V}$ satisfies:
\begin{enumerate}[label=(\roman*)]
	\item \emph{Gapped and bounded}: There exist $\lambda_{\max}> \Delta>0$ such that $\sigma(\bm{V})\subset [\Delta,\lambda_{\max}]$.
	\item \emph{Long-ranged}: There exist $J>0$ and $\alpha>D$ such that $|V_{ij}|\leq J/[1+\operatorname{dist}(i,j)]^{\as}$ for all $i,j\in\Lambda$.
\end{enumerate}
\end{assumption}
\begin{remark}
The gapped condition excludes zero modes and guarantees that the Boltzmann weight $e^{-\beta H}$ is trace-class for all $\beta > 0$, ensuring that the Gibbs state $\rho_{\beta} \coloneq e^{-\beta H}/\operatorname{Tr}(e^{-\beta H})$ is well-defined. The decay condition $\alpha > D$ is a standard requirement in studies of long-range interacting systems to ensure extensivity \cite{Defenu2023,Campa2014}. Moreover, this decay condition automatically implies the uniform boundedness of $\bm{V}$ via Schur's test: since $\bm{V}$ is symmetric, $\Vert{}\bm{V}\Vert{} \le \sup_{i\in \Lambda}\sum_{j\in \Lambda}\vert{}V_{ij}\vert{} \le J\sum_{x\in \mathbb{Z}^{D}}[1+\operatorname{dist}(0,x)]^{-\alpha} < \infty$.
\end{remark}

To formulate our first main result on correlation decay, we introduce the position covariance matrix $\bm{\Gamma}_{x}$ and momentum covariance matrix $\bm{\Gamma}_{p}$, with entries given for $i,j\in \Lambda$ by
\begin{subequations}\label{def_covariance}
	\begin{align}
		&	[\bm{\Gamma}_{x}]_{ij}\coloneq \operatorname{Tr}(x_{i}x_{j}\rho_{\beta})-\operatorname{Tr}(x_{i}\rho_{\beta})\cdot \operatorname{Tr}(x_{j}\rho_{\beta})\equiv \operatorname{Tr}(x_{i}x_{j}\rho_{\beta}),  \\
		& 	[\bm{\Gamma}_{p}]_{ij}\coloneq \operatorname{Tr}(p_{i}p_{j}\rho_{\beta})-\operatorname{Tr}(p_{i}\rho_{\beta}) \cdot \operatorname{Tr}(p_{j}\rho_{\beta})\equiv \operatorname{Tr}(p_{i}p_{j}\rho_{\beta}),
	\end{align}
\end{subequations} 
where we used $\operatorname{Tr}(x_{i}\rho_{\beta})=\operatorname{Tr}(p_{i}\rho_{\beta})=0$ for all $i\in \Lambda$ (by parity symmetry of $H$). Given the power-law decay of $\bm{V}$ in Assumption~\ref{assumption_V}, it is natural to ask whether $\bm{\Gamma}_{x}$ and $\bm{\Gamma}_{p}$ inherit the same decay exponent. Our first main theorem answers this in the affirmative:
\begin{theorem}[Power-Law Clustering of Covariance]\label{theorem_clustering}
Let $\bm{\Gamma}_{x}$ and $\bm{\Gamma}_{p}$ be the covariance matrices defined in \eqref{def_covariance} under Assumption~\ref{assumption_V}. Then there exist constants $K_{1},K_{2}>0$, independent of the system size $|\Lambda|$ and $\beta$, such that for all $i,j\in\Lambda$ and all $\beta>0$,
\begin{equation}\label{}
	\begin{aligned}[b]
		\max\{|[\bm{\Gamma}_{x}]_{ij}|,|[\bm{\Gamma}_{p}]_{ij}|\}\leq \frac{K_{1}+K_{2}\beta^{-1}}{[1+\operatorname{dist}(i,j)]^{\as}}. 
	\end{aligned}
\end{equation}
\end{theorem}

A direct consequence of covariance clustering is an area law for the bipartite mutual information. Consider a bipartition of the lattice into disjoint subsets $\Lambda = A \sqcup B$. The harmonic lattice Hamiltonian~\eqref{free_boson} decomposes accordingly as $H = H_{A} + H_{B} + H_{\partial}$,
where $H_{L} \coloneq \frac{1}{2}\sum_{i\in L} p_{i}^{2} + \frac{1}{2}\sum_{i,j\in L} V_{ij}x_{i}x_{j}$ ($L\in\{A,B\}$) denotes the subsystem Hamiltonian, and (using $V_{ij}=V_{ji}$ and $[x_{i},x_{j}]=0$)
\begin{equation}\label{H_partial}
	H_{\partial} \coloneq \sum_{i\in A,\, j\in B}V_{ij} x_{i} x_{j} 
\end{equation}
describes the coupling across the boundary between $A$ and $B$. Let $(\rho_{A},\rho_{B}) \coloneq (\operatorname{Tr}_{B}(\rho_{\beta}), \operatorname{Tr}_{A}(\rho_{\beta}))$ denote the reduced density operators of $\rho_{\beta}$, where $\operatorname{Tr}_{L}$ is the partial trace over $\bigotimes_{i\in L}\mathcal{H}_{i}$ for $L\in\{A,B\}$. The mutual information between $A$ and $B$ is defined as
\begin{equation}\label{def_mi}
	\mathcal{I}(A:B) \coloneq S(\rho_{A}) + S(\rho_{B}) - S(\rho_{\beta}),
\end{equation}
where $S(\cdot)$ denotes the von Neumann entropy. Our second main result establishes a thermal area law:
\begin{theorem}[Thermal Area Law]\label{theorem_area_law}
Let $\mathcal{I}(A:B)$ be the mutual information of the Gibbs state $\rho_{\beta}$ for the harmonic lattice Hamiltonian $H$ defined in \eqref{free_boson}, with potential matrix $\bm{V}$ satisfying Assumption~\ref{assumption_V}. Then there exist constants $C_{1},C_{2}>0$, independent of the system size $|\Lambda|$ and $\beta$, such that $\mathcal{I}(A:B)\leq (C_{1}+\beta C_{2}) \cdot |\partial A|$ holds for all $\beta>0$, with $|\partial A|$ being the boundary size of $A$.
\end{theorem}

\section{Proof of Main Results}
The proof of Theorem~\ref{theorem_area_law} combines the covariance decay in Theorem~\ref{theorem_clustering} with the Gibbs free energy variational principle. For clarity, we first prove Theorem~\ref{theorem_area_law} assuming Theorem~\ref{theorem_clustering}, and then present the proof of Theorem~\ref{theorem_clustering}.

\begin{proof}[Proof of Theorem \ref{theorem_area_law} assuming Theorem \ref{theorem_clustering}]
By the Gibbs free energy variational principle (see Lemma~16 in \cite{Tong2026} or Proposition~4 in \cite{Lemm2023}), the free energy functional $F(\rho)\coloneq \operatorname{Tr}(H\rho)-\beta^{-1}S(\rho)$ satisfies $F(\rho)\geq F(\rho_{\beta})$ for every density operator $\rho$ and every $\beta>0$. Choosing the trial state $\rho = \rho_{A}\otimes \rho_{B}$ and invoking $S(\rho_{A}\otimes \rho_{B})=S(\rho_{A})+S(\rho_{B})$, together with \eqref{def_mi}, we obtain
\begin{equation}\label{mi_variational}
	\mathcal{I}(A:B) \leq \beta \operatorname{Tr}\bigl[H(\rho_{A}\otimes\rho_{B}-\rho_{\beta})\bigr]=\beta \operatorname{Tr}\bigl[H_{\partial}(\rho_{A}\otimes\rho_{B}-\rho_{\beta})\bigr]=-\beta \operatorname{Tr}(H_{\partial}\rho_{\beta}).
\end{equation}
Here, the first equality uses $H=H_{A}+H_{B}+H_{\partial}$ and $\operatorname{Tr}[H_{L}(\rho_{A}\otimes\rho_{B})]=\operatorname{Tr}_{L}(H_{L}\rho_{L})=\operatorname{Tr}(H_{L}\rho_{\beta})$ for $L\in\{A,B\}$. The second equality holds because $\operatorname{Tr}[H_{\partial}(\rho_{A}\otimes\rho_{B})]=0$, which follows from $\operatorname{Tr}_{A}(x_{i}\rho_{A})=\operatorname{Tr}(x_{i}\rho_{\beta})=0$ for all $i\in A$ and similarly $\operatorname{Tr}_{B}(x_{j}\rho_{B})=\operatorname{Tr}(x_{j}\rho_{\beta})=0$ for all $j\in B$. Substituting \eqref{H_partial} into \eqref{mi_variational} yields
\begin{equation}\label{}
	\begin{aligned}[b]
		\mathcal{I}(A:B)\leq \beta \sum_{i\in A,j\in B}|V_{ij}|\,|\operatorname{Tr}(x_{i}x_{j}\rho_{\beta})|&=\beta \sum_{i\in A,j\in B}|V_{ij}|\,|[\bm{\Gamma}_{x}]_{ij}| 
		\\&\leq (\beta K_{1}+K_{2})J \sum_{i\in A,j\in B}\operatorname{dist}(i,j)^{-2\as}, 
	\end{aligned}
\end{equation}
where we applied Assumption~\ref{assumption_V} and Theorem~\ref{theorem_clustering}. Standard lattice estimates bound the resulting double sum by $C|\partial A|$ with a constant $C>0$ independent of the system size $|\Lambda|$ (since $\as > D$, see \cite{Minato2022} for details).
\end{proof}

The proof of Theorem~\ref{theorem_clustering} relies on two auxiliary lemmas, which we establish below before proving the main theorem. To obtain bounds uniform in the system size $|\Lambda|$, we invoke Theorem~5.1 of \cite{Shin2019}, which requires embedding the finite potential matrix into the algebra of bounded linear operators on $\ell^{2}(\mathbb{Z}^{D})$.

We adopt the relevant framework from \cite{Shin2019} in our notation. For any subset $\Lambda_{0}\subseteq \mathbb{Z}^{D}$, let $\ell^{2}(\Lambda_{0})$ denote the Hilbert space of square-summable sequences on $\Lambda_{0}$ with standard norm $\|\cdot\|_{\ell^{2}}$, and write $\ell^{2}\coloneq \ell^{2}(\mathbb{Z}^{D})$ for brevity. Let $\mathcal{B}(\ell^{2}(\Lambda_{0}))$ denote the algebra of bounded linear operators on $\ell^{2}(\Lambda_{0})$ equipped with the operator norm $\|\cdot\|_{\mathcal{B}(\ell^{2}(\Lambda_{0}))}$ (abbreviated $\mathcal{B}(\ell^{2})$ and $\|\cdot\|_{\mathcal{B}(\ell^{2})}$ when $\Lambda_{0}=\mathbb{Z}^{D}$). For a finite subset $\Lambda_{0}\subset\subset \mathbb{Z}^{D}$, 
we notice $\ell^{2}(\Lambda_{0})\cong \mathbb{C}^{|\Lambda_{0}|}$ and identify $\|\cdot\|_{\mathcal{B}(\ell^{2}(\Lambda_{0}))}$ with the standard matrix operator norm. Let $\{e_{i}\}_{i\in \mathbb{Z}^{D}}$ be the canonical orthonormal basis of $\ell^{2}$ with standard inner product $(\cdot,\cdot)$. For each $O\in \mathcal{B}(\ell^{2})$ with matrix entries $O_{ij}\coloneq (e_{i},O e_{j})$, we define $h_{O}(n)\coloneq \sup_{i,j\in \mathbb{Z}^{D}:\, \operatorname{dist}(i,j)\geq n} |O_{ij}|$ for $n\in\mathbb{N}_{0}$, together with the norm
\begin{equation}\label{}
	\begin{aligned}[b]
		\|O\|_{\mathcal{B}_{\as}} \coloneq \sup_{n\geq 0}h_{O}(n)(n+1)^{\as}
	\end{aligned}
\end{equation}
and the subspace
\begin{equation}\label{}
	\begin{aligned}[b]
		\mathcal{B}_{\as}(\mathbb{Z}^{D})\coloneq \{O\in \mathcal{B}(\ell^{2})\colon \|O\|_{\mathcal{B}_{\as}}<\infty\}.
	\end{aligned}
\end{equation}
Then the following quantitative Jaffard theorem result holds:
\begin{lemma}\label{lemma_jaffard}
Let $O\in \mathcal{B}_{\as}(\mathbb{Z}^{D})$ with $\as>D$ be invertible in $\mathcal{B}(\ell^{2})$. Then there exists a constant $C>0$, depending only on $\as$ and $D$, such that
\begin{equation}\label{shin_thm51}
	\begin{aligned}[b]
		\|O^{-1}\|_{\mathcal{B}_{\as}} &\leq C \|O^{-1}\|_{\mathcal{B}(\ell^{2})} \bigl(\|O^{-1}\|_{\mathcal{B}(\ell^{2})}\|O\|_{\mathcal{B}_{\as}}\bigr)^{\as/\min\{\as-D,1\}} \\
		&\quad \times \begin{cases} 1, & \text{if } \as \neq D+1, \\[0.3em] \bigl[\ln\bigl(\|O^{-1}\|_{\mathcal{B}(\ell^{2})}\|O\|_{\mathcal{B}_{\as}}+1\bigr)\bigr]^{D+1}, & \text{if } \as = D+1. \end{cases}
	\end{aligned}
\end{equation}
\end{lemma}
\begin{proof}
This is a special case of Theorem~5.1 in \cite{Shin2019} (with $r=\infty$, $r'=1$, and Beurling dimension $d=D$) applied to the simple connected graph $\mathcal{G}\coloneq (\mathbb{Z}^{D},E^{D})$ with edge set $E^{D}\coloneq \{\{i,j\}\subset\mathbb{Z}^{D}\colon \operatorname{dist}(i,j)=1\}$ and the usual counting measure.
\end{proof}

A direct consequence is the following uniform decay estimate for the resolvent of $\bm{V}$:
\begin{lemma}\label{lemma_reso_V}
	Let $\bm{V}$ be a real symmetric matrix satisfying Assumption~\ref{assumption_V}. For every $z\in \gamma = \partial([\Delta/2, 2\lambda_{\max}] \times [-1, 1])$, there exists a constant $C>0$, independent of the system size $|\Lambda|$ and $z$, such that for all $i,j\in\Lambda$,
	\begin{equation}\label{}
		\begin{aligned}[b]
			|[(z\bm{I}-\bm{V})^{-1}]_{ij}|\leq \frac{C}{[1+\operatorname{dist}(i,j)]^{\as}}.
		\end{aligned}
	\end{equation}
\end{lemma}
\begin{proof}
Let $\Lambda^{c} \coloneq \mathbb{Z}^{D} \setminus \Lambda$ and decompose $\ell^{2} = \ell^{2}(\Lambda) \oplus \ell^{2}(\Lambda^{c})$. Since $\sigma(\bm{V})\subset[\Delta,\lambda_{\max}]$ ($\Delta>0$) and $z\in\gamma$ lies outside $\sigma(\bm{V})$, the matrix $\bm{B}_{z} \coloneq z\bm{I}_{\Lambda} - \bm{V}$ is normal and invertible on $\ell^{2}(\Lambda)$, where $\bm{I}_{\Lambda}$ and $\bm{I}_{\Lambda^{c}}$ denote the identity operators on $\ell^{2}(\Lambda)$ and $\ell^{2}(\Lambda^{c})$, respectively. Embedding $\bm{B}_{z}$ into $\mathcal{B}(\ell^{2})$ via the block-diagonal operator $O_{z} \coloneq \bm{B}_{z} \oplus \Delta \bm{I}_{\Lambda^{c}}$ yields a bounded normal operator that is invertible in $\mathcal{B}(\ell^{2})$, with $O_{z}^{-1} = \bm{B}_{z}^{-1} \oplus \Delta^{-1} \bm{I}_{\Lambda^{c}}$.

We now apply Lemma~\ref{lemma_jaffard} to $O_{z}$. Notice that $\|O_{z}^{-1}\|_{\mathcal{B}(\ell^{2})}=\max\{\|\bm{B}_{z}^{-1}\|_{\mathcal{B}(\ell^{2}(\Lambda))},\Delta^{-1}\}$ and $\|\bm{B}_{z}^{-1}\|_{\mathcal{B}(\ell^{2}(\Lambda))}=(\min_{\mu\in \sigma(\bm{V})}|z-\mu|)^{-1}$ from the spectral mapping theorem. Clearly, for all $z\in\gamma$ we have $\|\bm{B}_{z}^{-1}\|_{\mathcal{B}(\ell^{2}(\Lambda))} \leq \max\{2\Delta^{-1},1\}$ and hence $\|O_{z}^{-1}\|_{\mathcal{B}(\ell^{2})} \leq \max\{2\Delta^{-1},1\}$ uniformly in $z\in\gamma$ and $|\Lambda|$. Furthermore, Assumption~\ref{assumption_V} gives $|[\bm{B}_{z}]_{ii}|\leq |z|+J$ for $i\in\Lambda$, $|[\bm{B}_{z}]_{ij}|=|V_{ij}|\leq J[1+\operatorname{dist}(i,j)]^{-\as}$ for distinct $i,j\in\Lambda$, and $[O_{z}]_{ii}=\Delta$ for $i\in\Lambda^{c}$ (with all entries mixing $\Lambda$ and $\Lambda^{c}$ or off-diagonal on $\Lambda^{c}$ vanishing). Consequently, $h_{O_{z}}(n) \leq (|z|+ J+\Delta)(n+1)^{-\as}$ for all $n\geq 0$, and therefore $\|O_{z}\|_{\mathcal{B}_{\as}} \leq |z|+J+\Delta \leq |2\lambda_{\max}+i|+J+\Delta$ uniformly for $z\in \gamma$. Substituting these uniform bounds into \eqref{shin_thm51} yields
	\begin{equation}
		\|O^{-1}_{z}\|_{\mathcal{B}_{\as}} \leq C_{1} 
	\end{equation}
	for some constant $C_{1}>0$ independent of $|\Lambda|$ and $z$. Finally, for any $i,j\in \Lambda$, setting $n_{0}=\operatorname{dist}(i,j)$ and reading off the $\ell^{2}(\Lambda)$ block gives $|[(z\bm{I}_{\Lambda}-\bm{V})^{-1}]_{ij}|=|[O_{z}^{-1}]_{ij}|\leq h_{O_{z}^{-1}}(n_{0})\leq \|O_{z}^{-1}\|_{\mathcal{B}_{\as}}(1+n_{0})^{-\as}\leq C_{1}[1+\operatorname{dist}(i,j)]^{-\as}$, which completes the proof.
\end{proof}
\begin{remark}
	The original statement of Jaffard's theorem \cite{Jaffard1990} (see also \cite{Koehldorfer2025} for a modern presentation) does not guarantee uniformity of the constant $C$ with respect to the matrix size. It is therefore essential to invoke a quantitative (norm-controlled) version of Jaffard's theorem \cite{Groechenig2013,Shin2019}.
\end{remark}
Equipped with Lemma~\ref{lemma_reso_V}, we now prove Theorem~\ref{theorem_clustering}.

\begin{proof}[Proof of Theorem \ref{theorem_clustering}]
	To begin with, it is well-known~\cite{Audenaert2002,Anders2007} that the covariance matrices admit the explicit representations
	\begin{subequations}\label{explicit_covariance}
		\begin{align}
			\bm{\Gamma}_{x} &= \frac{1}{2} \bm{V}^{-1/2}\qty[\bm{I} + 2\qty(e^{\beta \bm{V}^{1/2}} - \bm{I})^{-1}]=\frac{1}{2}\bm{V}^{-1/2}\coth \frac{\beta \bm{V}^{1/2}}{2}, \\
			\bm{\Gamma}_{p} &= \frac{1}{2} \bm{V}^{1/2}\qty[\bm{I} + 2\qty(e^{\beta \bm{V}^{1/2}} - \bm{I})^{-1}]=\frac{1}{2}\bm{V}^{1/2}\coth \frac{\beta \bm{V}^{1/2}}{2},
		\end{align}
	\end{subequations}
	where $\bm{I}$ denotes the $|\Lambda|\times |\Lambda|$ identity matrix. Since $\bm{V}$ is bounded and real symmetric, these matrix functions are well-defined via the spectral theorem. By Assumption~\ref{assumption_V}, $\bm{V}$ is strictly positive and gapped, with $\sigma(\bm{V})\subset [\Delta,\lambda_{\max}]$ ($\Delta>0$). Define $f(z) \coloneq \frac{1}{2} z^{-1/2} \coth(\beta z^{1/2}/2)$ on the open right half-plane $\{z \in \mathbb{C} \colon \operatorname{Re} z > 0\}$, where for convenience we fix $z^{1/2}$ to be the principal branch satisfying $\operatorname{Re} z^{1/2} > 0$. Since all singularities of $f$ (namely $z = -4\pi^{2}k^{2}/\beta^{2}$ for $k \in \mathbb{Z}_{\ge 0}$) lie on the non-positive real axis, $f$ is holomorphic on this domain. Choosing the counterclockwise rectangular contour $\gamma\coloneq \partial([\Delta/2, 2\lambda_{\max}] \times [-1, 1])$, which encloses $\sigma(\bm{V})$, the holomorphic functional calculus gives
	\begin{equation}\label{}
		\begin{aligned}[b]
			\bm{\Gamma}_{x}=\frac{1}{2\pi i}\int_{\gamma}\mathrm{d}z\,f(z)(z\bm{I}-\bm{V})^{-1}.
		\end{aligned}
	\end{equation} 
Lemma~\ref{lemma_reso_V} guarantees that the off-diagonal entries of $(z\bm{I}-\bm{V})^{-1}$ decay as a power law in $\operatorname{dist}(i,j)$, uniformly in $z\in\gamma$ and $|\Lambda|$. Consequently, there exist constants $C,C_{1},C_{2}>0$ independent of $|\Lambda|$, $z$, and $\beta$ such that
\begin{equation}\label{}
	\begin{aligned}[b]
		|[\bm{\Gamma}_{x}]_{ij}|&\leq (2\pi)^{-1}|\gamma|\sup_{z\in \gamma}|f(z)| \cdot C \qty[1+\operatorname{dist}(i,j)]^{-\as}\leq \frac{C_{1}+C_{2}\beta^{-1}}{[1+\operatorname{dist}(i,j)]^{\as}}. % [CHECK: Factor 1/2 from \Gamma_x = (1/2) f(V) should also be accounted for in the first inequality.]
	\end{aligned}
\end{equation}
Here, the first inequality follows from Lemma~\ref{lemma_reso_V} (with $|\gamma|$ denoting the arc length of $\gamma$). For the second inequality, note that $|\gamma| = 4\lambda_{\max} - \Delta + 4$ is independent of $\beta$ and $|\Lambda|$, while for every $z\in \gamma$ we have $|z|^{-1/2}\leq (\operatorname{Re}z)^{-1/2}\leq (\Delta/2)^{-1/2}$ and $|\coth(\beta z^{1/2}/2)|\leq 1+|2/(e^{\beta z^{1/2}}-1)|\leq 1+2\beta^{-1}|\operatorname{Re}z^{1/2}|^{-1}\leq 1+2\beta^{-1}(\Delta/2)^{-1/2}$. A parallel argument applies to $\bm{\Gamma}_{p}$ with $g(z)\coloneq z^{1/2}\coth(\beta z^{1/2}/2)/2$, using $|z|^{1/2}\leq (|2\lambda_{\max}+i|)^{1/2}$ on $\gamma$. 
\end{proof}

\section*{Acknowledgements}
X.-H.T. was supported by the FoPM, WINGS Program, the University of Tokyo. X.-H.T. acknowledges Zongping Gong and Naomichi Hatano for fruitful discussions.

This work was conceptually completed in mid-2025, with the ideas and proofs developed by the author. X.-H.T. would like to thank Gemini 3 Pro for assistance with the literature search: having realized that the key step reduces to showing that the inverse of a matrix with off-diagonal power-law decay inherits the same decay, we suspected this fundamental property had been established earlier in mathematics, but initial searches did not locate it. Using Gemini 3 Pro Deep Research led us to Jaffard's seminal paper \cite{Jaffard1990} in harmonic analysis (originally written in \emph{French}), which subsequently directed us to the quantitative refinements used here. The writing of the first draft was also polished with Gemini 4 Neon.

\section*{Data Availability}
This work did not include the generation or analysis of datasets.

\section*{Conflict of Interest}
The authors have no conflict of interest to declare.
\nocite{Bibtexkey} % [CHECK: Remove undefined placeholder citation \nocite{Bibtexkey}.]
\bibliographystyle{unsrt}
\bibliography{ref}

\begin{thebibliography}{10}

\bibitem{Plenio2005}
Martin~B Plenio, Jens Eisert, J~Dreissig, and Marcus Cramer.
\newblock Entropy, entanglement, and area: analytical results for harmonic
  lattice systems.
\newblock {\em Physical review letters}, 94(6):060503, 2005.

\bibitem{Nachtergaele2007}
Bruno Nachtergaele, Hillel Raz, Benjamin Schlein, and Robert Sims.
\newblock Lieb-robinson bounds for harmonic and anharmonic lattice systems.
\newblock {\em arXiv preprint arXiv:0712.3820}, 2007.

\bibitem{Anders2007}
Janet Anders and Andreas Winter.
\newblock Entanglement and separability of quantum harmonic oscillator systems
  at finite temperature.
\newblock {\em arXiv preprint arXiv:0705.3026}, 2007.

\bibitem{Cramer2006}
Marcus Cramer, Jens Eisert, Martin~B Plenio, and J~Dreissig.
\newblock Entanglement-area law for general bosonic harmonic lattice systems.
\newblock {\em Physical Review A—Atomic, Molecular, and Optical Physics},
  73(1):012309, 2006.

\bibitem{Cramer2006a}
Marcus Cramer and Jens Eisert.
\newblock Correlations, spectral gap and entanglement in harmonic quantum
  systems on generic lattices.
\newblock {\em New Journal of Physics}, 8(5):71--71, 2006.

\bibitem{Schuch2006}
Norbert Schuch, J~Ignacio Cirac, and Michael~M Wolf.
\newblock Quantum states on harmonic lattices.
\newblock {\em Communications in mathematical physics}, 267(1):65--92, 2006.

\bibitem{Wolf2008}
Michael~M Wolf, Frank Verstraete, Matthew~B Hastings, and J~Ignacio Cirac.
\newblock Area laws in quantum systems: mutual information and correlations.
\newblock {\em Physical review letters}, 100(7):070502, 2008.

\bibitem{Jaffard1990}
Stephane Jaffard.
\newblock Propri{\'e}t{\'e}s des matrices {\guillemotleft}bien
  localis{\'e}es{\guillemotright} pr{\`e}s de leur diagonale et quelques
  applications.
\newblock In {\em Annales de l'Institut Henri Poincar{\'e} C, Analyse non
  lin{\'e}aire}, volume~7, pages 461--476. Elsevier, 1990.

\bibitem{Shin2019}
Chang~Eon Shin and Qiyu Sun.
\newblock Polynomial control on stability, inversion and powers of matrices on
  simple graphs.
\newblock {\em Journal of Functional Analysis}, 276(1):148--182, 2019.

\bibitem{Groechenig2013}
Karlheinz Gr{\"o}chenig and Andreas Klotz.
\newblock Norm-controlled inversion in smooth banach algebras, i.
\newblock {\em Journal of the London Mathematical Society}, 88(1):49--64, 2013.

\bibitem{Tong2026}
Xin-Hai Tong, Tomotaka Kuwahara, and Zongping Gong.
\newblock Clustering theorem for bose--hubbard class gibbs states.
\newblock {\em Communications in Mathematical Physics}, 407(12):245, 2026.

\bibitem{Tong2025}
Xin-Hai Tong and Tomotaka Kuwahara.
\newblock Toward a complexity classification of high-temperature bosons:
  Computational tractability and power-law clustering.
\newblock {\em arXiv preprint arXiv:2509.25572}, 2025.

\bibitem{Defenu2023}
Nicolo Defenu, Tobias Donner, Tommaso Macr{\`\i}, Guido Pagano, Stefano Ruffo,
  and Andrea Trombettoni.
\newblock Long-range interacting quantum systems.
\newblock {\em Reviews of Modern Physics}, 95(3):035002, 2023.

\bibitem{Campa2014}
Alessandro Campa, Thierry Dauxois, Duccio Fanelli, and Stefano Ruffo.
\newblock {\em Physics of long-range interacting systems}.
\newblock OUP Oxford, 2014.

\bibitem{Lemm2023}
Marius Lemm and Oliver Siebert.
\newblock Thermal area law for lattice bosons.
\newblock {\em Quantum}, 7:1083, 2023.

\bibitem{Minato2022}
Takaaki Minato, Koudai Sugimoto, Tomotaka Kuwahara, and Keiji Saito.
\newblock Fate of measurement-induced phase transition in long-range
  interactions.
\newblock {\em Physical review letters}, 128(1):010603, 2022.

\bibitem{Koehldorfer2025}
Lukas K{\"o}hldorfer and Peter Balazs.
\newblock On the inverse-closedness of operator-valued matrices with polynomial
  off-diagonal decay.
\newblock In {\em 2025 International Conference on Sampling Theory and
  Applications (SampTA)}, pages 1--5. IEEE, 2025.

\bibitem{Audenaert2002}
Koenraad Audenaert, Jens Eisert, Martin~B Plenio, and Reinhard~F Werner.
\newblock Entanglement properties of the harmonic chain.
\newblock {\em Physical Review A}, 66(4):042327, 2002.

\end{thebibliography}
\end{document}